\documentclass[acmsmall,screen]{acmart}
\AtBeginDocument{%
  \providecommand\BibTeX{{%
    \normalfont B\kern-0.5em{\scshape i\kern-0.25em b}\kern-0.8em\TeX}}}

\setcopyright{acmlicensed}
\copyrightyear{2026}
\acmYear{2026}
\acmDOI{XXXXXXX.XXXXXXX}

\acmJournal{TOSEM}
\acmVolume{1}
\acmNumber{1}
\acmArticle{1}
\acmMonth{1}

\usepackage{algorithmic}
\usepackage{balance}
\usepackage{colortbl}
\usepackage{comment}
\usepackage{fancyvrb}
\usepackage{listings}
\usepackage{lscape}
\usepackage{makecell}
\usepackage{multirow}
\usepackage{tabularx}
\usepackage{textcomp}
\usepackage{xspace}
\usepackage{array}
\usepackage{enumitem}

\definecolor{codegreen}{RGB}{0,110,0}
\definecolor{codeblue}{RGB}{0,0,150}
\definecolor{codegray}{RGB}{90,90,90}

\lstdefinelanguage{Solidity}{
  keywords={
    address, assert, bool, call, contract, else, external, false,
    function, if, internal, mapping, memory, payable, private,
    public, pure, require, returns, storage, true, uint, uint256,
    view
  },
  keywordstyle=\color{codeblue}\bfseries,
  comment=[l]{//},
  morecomment=[s]{/*}{*/},
  commentstyle=\color{codegreen}\itshape,
  stringstyle=\color{codegray},
  morestring=[b]",
  sensitive=true
}

\lstdefinestyle{soliditystyle}{
  language=C,
  basicstyle=\ttfamily\scriptsize,
  keywordstyle=\color{blue}\bfseries,
  commentstyle=\color{green!60!black},
  stringstyle=\color{red},
  numbers=left,
  numberstyle=\tiny\color{gray},
  numbersep=5pt,
  frame=none,
  xleftmargin=0.5cm,
  xrightmargin=0cm,
  aboveskip=0pt,
  belowskip=0pt,
  breaklines=true,
  showspaces=false,
  showstringspaces=false,
  tabsize=2,
  escapeinside={\%*}{*)},
  morekeywords={function,returns,uint256,address,override,public,external,virtual,require,unchecked,return}
}

\definecolor{LightCyan}{rgb}{0.88,1,1}
\definecolor{Gray}{gray}{0.9}

\begin{document}

\title{A Semantic Taxonomy of Code-Comment Inconsistencies in Smart Contracts}

\author{Ermanno Francesco Sannini}
\email{e.sannini@studenti.unisannio.it}
\orcid{0009-0006-7698-4730}
\affiliation{%
  \institution{University of Sannio}
  \city{Benevento}
  \country{Italy}
}

\author{Francesco Salzano}
\email{francesco.salzano@unimol.it}
\orcid{0000-0002-1029-4861}
\affiliation{%
  \institution{University of Molise}
  \city{Pesche}
  \country{Italy}
}

\author{Fiorella Zampetti}
\email{fzampetti@unisannio.it}
\orcid{0000-0001-7098-8964}
\affiliation{%
  \institution{University of Sannio}
  \city{Benevento}
  \country{Italy}
}

\author{Simone Scalabrino}
\email{simone.scalabrino@unimol.it}
\orcid{0000-0003-1764-9685}
\affiliation{%
  \institution{University of Molise}
  \city{Pesche}
  \country{Italy}
}

\author{Rocco Oliveto}
\email{rocco.oliveto@unimol.it}
\orcid{0000-0002-7995-8582}
\affiliation{%
  \institution{University of Molise}
  \city{Pesche}
  \country{Italy}
}

\author{Remo Pareschi}
\email{remo.pareschi@unimol.it}
\orcid{0000-0002-4912-582X}
\affiliation{%
  \institution{University of Molise}
  \city{Pesche}
  \country{Italy}
}

\author{Corrado Aaron Visaggio}
\email{corrado.visaggio@unifg.it}
\orcid{0000-0002-0558-4450}
\affiliation{%
  \institution{University of Foggia}
  \city{Foggia}
  \country{Italy}
}

\author{Andrea Di Sorbo}
\email{disorbo@unisannio.it}
\orcid{0000-0002-3192-739X}
\affiliation{%
  \institution{University of Sannio}
  \city{Benevento}
  \country{Italy}
}

\begin{abstract}
In immutable blockchain environments, accurate smart contract documentation is as critical as flawless code. Code-Comment Inconsistencies (CCIs) create
dangerous blind spots, driving developer misunderstanding and potentially masking hidden vulnerabilities. However, existing CCI taxonomies focus on traditional software, documentation compliance, or self-admitted technical debt, while smart contract detection tools mostly target header comments, leaving semantic mismatches in inline comments largely unexplored. To address this gap, we present an
empirical study of Solidity CCIs, \textit{i.e.,} instances where comments induce erroneous mental models of the executable code. Through an open card sorting procedure on a sample of function-comment pairs from active Ethereum
contracts, and a further sample used to check theoretical saturation, we derived a domain-specific CCI taxonomy organized into four dimensions, 10 categories, and 14 sub-categories. The taxonomy applies to both header and inline comments, which exhibit different distributions of inconsistencies. We compared the taxonomy against five
existing taxonomies, and qualitatively assessed its clarity, usefulness, and expressiveness through a survey with 16 smart contract practitioners and
researchers, also collecting the negative effects they associate with each category and analyzing the role of their experience. Our results provide an empirical foundation for semantic-aware CCI detection tools in smart contracts.
\end{abstract}




\maketitle

\section{Introduction}
\label{sec:intro}
The development of conventional systems is mostly an iterative process, involving a continuous loop of updates, patches, and runtime adaptations. However, adapting this process to blockchain technology, where digital transactions are recorded within a decentralized and immutable ecosystem across global supply chains and financial markets~\cite{Supply}, presents unique challenges~\cite{chen2021maintenance}. Indeed, the cryptographic ledger guarantees that once an instruction is committed, it becomes an unmodifiable part of digital history, executed without the need for centralized intermediaries~\cite{blockchain}.
Smart Contracts~(SCs) are the main execution engines of this environment. Popularized by the Ethereum network~\cite{Buterin}, these autonomous instructions translate complex agreements into self-executing, state-dependent programs~\cite{vacca2021systematic}. However, bringing this logic into an immutable execution environment raises an operational paradox. While immutability grants protocols transparency and cryptographic verifiability, it removes the safety wall of post-deployment error correction~\cite{rosa2025and}. Since SCs manage vast decentralized capital, precise code execution and clear and consistent documentation are foundational requirements for safeguarding protocol security and capital integrity~\cite{vacca2024functional}.

In traditional software engineering, high-quality documentation reduces cognitive overhead, simplifies integration, and prevents architectural degradation~\cite{large-scale}. While synchronized comments enable auditors and developers to easily verify program logic, documentation drift can result in severe consequences. A Code-Comment Inconsistency (CCI) occurs when documentation diverges from actual behavior, leading to developer misunderstandings, hidden vulnerabilities, and latent technical debt~\cite{decade}.
While the software engineering community has spent decades studying code-comment synchronization, traditional frameworks are unsuitable for the unique constraints of decentralized applications. Indeed, CCI taxonomies are largely built looking at object-oriented paradigms, and are mainly focused on API maintenance lifecycles and enterprise software patterns~\cite{large-scale}. Recent studies tailored to the SC ecosystem, instead, remain fragmented, only providing a high-level assessment of documentation adequacy~\cite{cheng2024characterizing,sannini2026silence}. 
In addition, automated detection tools tailored to SCs, such as
DocCon~\cite{DocCon}, SmartCoCo~\cite{hao2023smartcoco}, and
CCIHunter~\cite{li2026ccihunter}, mostly rely on syntactic
pattern-matching and focus almost exclusively on public NatSpec headers,
overlooking inline comments that detail local execution logic and
assumptions~\cite{steidl2013quality}. 
While recent general-purpose approaches leverage Large Language Models to detect and repair inline comment smells, including misleading comments~\cite{inlinesmells2025}, their language- and domain-agnostic nature leaves them blind to SC-specific semantics, such as gas consumption, transaction reverts, inherited and delegated behavior, and the immutability of deployed code. Consequently, inconsistencies that mask flawed security reasoning, broken access control logic, or state-change misunderstandings remain hidden in the codebase. Ultimately, without a domain-specific empirical taxonomy to define and ground these nuances, such critical CCIs remain both unclassified and undetectable.
 
To fill this gap, this paper introduces a comprehensive empirical study guided by the idea of misleading reliance. Rather than checking for syntactic completeness against documentation standards~\cite{StandardDocumentation}, we identify a CCI when the natural language assertion of a comment (either a header or an inline comment) forms an erroneous mental model of what the function actually does, \textit{i.e.,} a reader relying on the comment would mispredict the function's behavior. This criterion draws the boundary between CCIs and general documentation-quality issues or comment smells~\cite{jabrayilzade2024taxonomy}: a comment that is incomplete, vague,
obvious, or poorly written is not a CCI per se, and it is labeled as such only when it also misleads the reader about the implemented semantics.
Accordingly, an omission (\textit{e.g.,} an undocumented return value or an unmentioned state update) is labeled as a CCI only when the missing information leads the comment to convey a wrong picture of the function's behavior, and not when it merely leaves the reader uninformed. Likewise, a comment asserting that a value or behavior can be modified after deployment,
while the code makes it constant, immutable, or non-updatable, is a CCI
because it contradicts the execution and deployment constraints of the
contract. Since deployed SC code cannot be patched in place (barring explicit upgradeability patterns), such misunderstandings are not transient maintenance issues: they persist for the whole lifetime of the contract and can lead to incorrect interactions, unhandled reverts, financial losses, or security
vulnerabilities.

Our goal is to define and categorize CCIs in SCs across four structural and semantic dimensions, \textit{i.e.}, Business Logic, Security, Interface, and Delegation. To this end, we employed a systematic manual open-coding procedure on a statistically significant sample of 784 function-comment pairs, evenly split between header and inline comments, extracted from an existing and up-to-date large-scale dataset~\cite{sannini2026identifying} of $296,343$ SCs from Etherscan. 
To guarantee structural validity and ensure our classifications captured all recurring real-world inconsistencies, the resulting taxonomy was subjected to a theoretical saturation check using an entirely independent sample, \textit{i.e.,} 392 function-comment pairs, evenly split between header and inline comments.  
Furthermore, we compared our derived categories against five existing taxonomies and qualitatively assessed the clarity, usefulness, and expressiveness of the taxonomy through a survey with 16 SC practitioners and researchers (four of them with up to ten years of SC development experience). We use the survey to gather feedback on the categories and their perceived negative effects, and we discuss the impact of the respondents’ experience on the results.

As a result, we present and discuss a multi-dimensional taxonomy of CCI inconsistencies occurring in Solidity SCs, made up of 10 categories, further specialized into 14 sub-categories. Our findings reveal different distributions of inconsistencies between header and inline comments: header comments mostly mislead readers about the function interface (\textit{e.g.}, parameters, return values, and access
restrictions), while inline comments more often misrepresent local execution logic, introducing flawed assumptions regarding function behavior, vulnerability exposure, and gas consumption. Furthermore, we do not claim that every category in our taxonomy represents a fundamentally new type of documentation defect. Indeed, mapping our taxonomy against five prior taxonomies shows three groups of categories: (i) categories capturing conceptsc intrinsic to SCs, such as Ignore Immutability, \textit{i.e.}, assumptions incompatible with the immutability of deployed code, and False Sense of
Protection, \textit{i.e.}, security assertions whose interpretation depends on the SC threat model and execution semantics; (ii) categories that have conventional analogues but carry SC-specific operational and financial consequences, such as Hidden Check, which causes deterministic reverts that still cost gas, and Underspecified Delegation, which obscures asset transfers and Ether handling hidden in inherited logic and external calls; and (iii) domain adaptations of established documentation issues, whose
value lies in a finer granularity reflecting SC constraints. Existing
taxonomies can label most of our instances, but only at a level of
abstraction (\textit{e.g.}, ``Correctness'' or ``Completeness'') that conflates inconsistencies with very different security impact in SCs.

To sum up, the main contributions of our paper are:
\begin{itemize}

\item A manual analysis of 1,176 function-comment pairs from up-to-date real-world Solidity SCs, characterizing CCIs in both header and inline comments.
\item A domain-specific taxonomy of CCIs, grounded in an explicit
misleading-reliance criterion that separates CCIs from general documentation-quality issues.
\item A mapping against five prior taxonomies that distinguishes categories intrinsic to SCs from domain adaptations of known documentation issues.
\item A qualitative assessment of the taxonomy through a survey with 16 SC
practitioners and researchers.
\end{itemize}

\smallskip
\textbf{Replication package:} 
We publicly release everything needed to replicate all the results of our experiment~\cite{dataset}.


\section{Motivating example}
\label{sec:motivated}

A representative example of CCI in NatSpec-style comment appears in the \texttt{BasicToken} contract~\cite{etherscan_0xdac17f958d2ee523a2206206994597c13d831ec7}.  
\begin{lstlisting}[language=Solidity,basicstyle=\scriptsize\ttfamily,caption={Example of function-level code-comment inconsistency in \texttt{BasicToken.transfer()}.},label={lst:header}]

/**@dev transfer token for a specified address
    @param _to The address to transfer to.
    @param _value The amount to be transferred.*/
function transfer(address _to, uint _value) public onlyPayloadSize(2 * 32) {
    uint fee = (_value.mul(basisPointsRate)).div(10000);
    if (fee > maximumFee){ 
        fee = maximumFee; }
    uint sendAmount = _value.sub(fee);
    balances[msg.sender]= balances[msg.sender].sub(_value);
    balances[_to] = balances[_to].add(sendAmount);
    if (fee > 0) {
        balances[owner] = balances[owner].add(fee);
        Transfer(msg.sender, owner, fee);}
    Transfer(msg.sender, _to, sendAmount);}
\end{lstlisting}

As we can see in Listing~\ref{lst:header}, the comment of the \texttt{transfer()} function describes \texttt{\_value} as ``the amount to be transferred''. However, the implementation does not credit the recipient with the full value supplied by the caller. The sender is debited by \texttt{\_value}, whereas the recipient receives only \texttt{sendAmount}, computed as \texttt{\_value - fee}. When the fee is greater than zero, the deducted amount is credited to the contract owner and recorded through a separate \texttt{Transfer} event. Thus, relying on the header comment alone may lead an integrator or auditor to interpret \texttt{\_value} as the amount received by \texttt{\_to}, while the implementation actually encodes a fee-based transfer semantics.

However, code-comment inconsistencies in SCs cannot be studied only through function-level documentation. Function-level comments typically describe what and how a function offers to external users, whereas inline comments often explain why a specific implementation choice is considered correct or safe. This distinction motivates our taxonomy, which explicitly separates inconsistencies affecting interface documentation from those affecting business logic, security assumptions, state manipulation, and delegated behavior inside the function body.

CCIs are not homogeneous; they span numerical computations, state modifications, access control, and delegated behaviors. Treating these diverse discrepancies as a single binary concept offers limited insight into their distinct causes, consequences, and detectability. 

\section{Study Design}
\label{sec:design}

The \textit{goal} of the study is to characterize CCIs in SCs. The \textit{quality focus} pertains to CCIs specific to SCs (and their differences from traditional CCIs), with the long-term goal of improving their reliability. Based on our stated goal, we answer the following research question:

\begin{itemize}
    \item \textbf{RQ}: \textit{How can Code-Comment Inconsistencies in smart contracts be categorized across structural and semantic domain dimensions?} 
\end{itemize}

To build the CCIs taxonomy, we manually analyzed function headers and inline comments sampled from 296,343 active and up-to-date Ethereum SCs. 
When checking for an inconsistency, we go beyond simply checking for missing information. Indeed, the presence of a CCI is assessed by checking whether a simple analysis of the function's documentation (headers and inline comments) leads to the definition of a mental model that diverges from the function's semantics, \textit{i.e.,} what the function does.
To assess the extracted CCIs, we have also surveyed 16 practitioners, of whom 12 are junior developers (less than one year of experience in SC development), while the remaining four have up to 10 years of SC development experience, and we compared them to existing CCI taxonomies. 

\subsection{Data Collection}
To identify the function-comment pairs to be analyzed to build up the taxonomy, we started from a large-scale dataset of active and up-to-date Ethereum SCs released by Sannini et al.~\cite{sannini2026identifying}. We chose this dataset for three reasons. First, it is built exclusively from public and verifiable sources: contract addresses were retrieved from Google BigQuery, restricted to
contracts with at least ten transactions and recent activity, and their source code was collected from Etherscan. After deduplication, it includes 82,337
unique files, 296,343 contracts, and 2,705,194 functions, and it reflects contemporary Solidity development (82.07\% of the contracts target Solidity
0.8). Second, we use the dataset only as a sampling frame, \textit{i.e.,} we rely solely on the contract source code it collects, and not on any label,
metric, or tool output produced by its authors (\textit{e.g.,} the semantic clone annotations). Third, every sampled function-comment pair was manually
inspected by multiple coders against the actual code, so collection or parsing errors in the dataset are likely to have surfaced during the annotation.

We filtered the dataset to retain only ``documented'' functions, \textit{i.e.,} functions containing header comments, inline comments within the function body, or both. This procedure yielded 64,658 functions with header comments across 7,180 unique contracts, and 77,027 functions containing at least one inline comment across 27,149 unique contracts. Since manually analyzing all candidate function-comment pairs would be time-consuming, we created a statistically
significant randomly stratified sample, where the strata represent the quartiles of the distribution of transaction counts, used as a proxy for
contract usage intensity. The stratification ensures that we capture a balanced spectrum of contract activity, from niche deployments to high-traffic
protocols, limiting the selection bias towards a specific class of contracts, \textit{e.g.,} low-activity contracts or high-traffic DeFi protocols. The
sampling was applied separately to functions with header comments and to functions with at least one inline comment, resulting in two samples of 392 function-comment pairs each. Each sample guarantees a margin of error of
$\pm$5\% with a confidence level of 95\%. Such samples serve as the foundation for defining the CCIs taxonomy.

\subsection{Taxonomy Construction}
\label{sec:construct}
To build our CCI taxonomy, we employed an open card sorting procedure~\cite{seaman1999qualitative}. Multiple independent annotators analyzed the data without predefined categories, collectively establishing the taxonomy through an inductive approach. Our choice is motivated by two factors: (i) the exploratory nature of our study, \textit{i.e.,} the unavailability of CCI taxonomies tailored to the SC domain, and (ii) the need to avoid forcing unique, domain-specific characteristics into existing categories derived from conventional software. This aligns with previous empirical studies building domain-specific taxonomies from manually inspected software artifacts~\cite{rosa2025and,yahmed2023deploying,pantiuchina2021developers}. 

By using a three-step evaluation pipeline, three authors of the paper (henceforth referred to as coders) defined the CCI taxonomy, answering our research question. 

\subsubsection{Manual Annotation}
The first step involved two coders who independently annotated each function-comment pair in both samples, assigning a label describing the type of inconsistency existing between the function body and its attached comments, if any. Specifically, 
the manual annotation was conducted to classify each function-comment pair as: \textit{yes} if the comment, as it has been written, creates an incorrect or misleading mental model of what the underlying code does; \textit{no} otherwise.  Comments that are merely vague, obvious, redundant, or incomplete, without inducing a wrong expectation about the function's behavior, were labeled
\textit{no}, as they represent comment smells rather than CCIs. Omissions were labeled \textit{yes} only when the missing information led to a
mispredicted behavior. For all pairs classified as \textit{yes}, the coders also assigned one or more labels by characterizing the observed inconsistency, accounting for four different dimensions, \textit{i.e.,} \textit{Business Logic}, \textit{Security}, \textit{Interface}, and \textit{Delegation}. Specifically, for each instance, coders assigned a preliminary label and recorded a motivation explaining why the comment may mislead a reader with respect to the corresponding implementation. 

Aligned with the traditional software inconsistencies identified by Wen et al.~\cite{large-scale}, the \textbf{Business Logic} dimension focuses on the agreement between documented and actual behavior. 
To evaluate this dimension, the coders primarily identified discrepancies in formulas, values, and operations. They also flagged instances where the comment described a state manipulation in a way that contradicted or hid relevant state changes performed by the code. Motivated by the critical role of access control in SC~\cite{durieux2020empirical}, the \textbf{Security} dimension evaluates the coherence of modifiers, guard clauses, and overall protective mechanisms to expose instances that might induce a false sense of protection. Here, coders searched for keywords spotting role mismatches, \textit{e.g.,} admin, owner, or whitelist, as well as condition mismatches, where a comment claims a function will revert under specific parameters, but the actual \texttt{require} statement evaluates a completely different constraint. 
The \textbf{Interface} dimension, instead, aims at capturing the inconsistencies in public-facing contract structures. This dimension builds upon the Ethereum NatSpec standard and incorporates the API consistency principles highlighted in \texttt{DocCon}~\cite{DocCon}. For this dimension, coders searched for confusing or inconsistent terminology in the contract actor, the return type, or the directional flow of the interface. Last, but not least, the \textbf{Delegation} dimension is derived from \textit{CCIHunter}~\cite{li2026ccihunter}, and aims at capturing inconsistencies when re-using and customizing external functions.

\subsubsection{Category Refinement}
During the second step, three coders jointly worked to conduct the card sorting~\cite{spencer2009card} on the labels extracted from the 784 function-comment pairs. The goal was to merge similar labels (\textit{i.e.,} labels having the same meaning with different wording) and group labels into categories. The card sorting was conducted through an iterative process. First, both initial coders in a plenary session went through each annotated instance to verify and remove any disagreement, trying to identify appropriate taxonomy categories, creating new ones when needed, and achieving consistency of category naming.  Cases that remain ambiguous are resolved by involving a third coder, not involved in the previous step. After this process, the third coder has been involved to refine the structure of the taxonomy by identifying further merging opportunities. Across four dimensions, we defined 10 categories and 14 sub-categories. Of the 784 analyzed comment pairs, 282 contained at least one inconsistency (165 in headers and 117 inline). Note that, following Díaz et al.~\cite{diaz23}, we did not compute inter-rater reliability metrics, since the definition of our taxonomy was iterative and exploratory. 


\subsubsection{Theoretical Saturation}
In the third and final step, two coders not involved in the previous annotation procedure used the defined taxonomy to manually annotate a different statistically significant sample of 392 function-comment pairs, equally split between header and inline comments, with no overlap with the two samples used in the first step. This step aims at empirically verifying whether the defined taxonomy is comprehensive and reaches theoretical \textit{saturation}. 
The coders agreed in $\simeq 91\%$ of the cases on whether a pair contains an inconsistency or not. While this percentage seems high, it
is still possible that they could have agreed by chance. Therefore, we computed
the Cohen’s $k$~\cite{cohen1960coefficient}, which resulted in \textbf{$0.82$}, which indicates a very high level of agreement. Also, we computed the agreement rate in terms of the kind of inconsistency each coder associated with the pair, using 
the Krippendorff’s $\alpha$ reliability coefficient~\cite{krippendorff2018content} as the labeling was incomplete and multiple labels could be assigned to the same pair. We obtained a reliability coefficient \textbf{$\alpha = 0.93$}, which is
considered an almost perfect agreement. Similarly to the previous cases, all disagreements have been resolved by a joint discussion involving a third coder used as a moderator. Out of the 392 analyzed instances, we found 214 function-comment pairs having at least one inconsistency, of which 125 occur in header specifications, while 89 are inlined in the function body. 
No new categories were identified during this step, likely indicating that the taxonomy had reached saturation and required no further modification. 

\subsection{Taxonomy Validation}



We surveyed practitioners to assess the defined taxonomy and to collect additional feedback on it. Specifically, we wanted to understand whether the resulting categories are understandable, useful, and sufficiently expressive for reasoning about CCIs in SCs, and which negative effects practitioners associate
with each of them when reading or auditing SC functions.

We designed the survey according to guidelines from social science and software engineering~\cite{groves2011survey}. The survey is organized into three sections. After introducing the study goal and the definition of CCI, the first section asks for demographic information, \textit{i.e.,} highest education
qualification, current role, years of development experience, and years of development experience in SCs. In the second section, participants evaluated the categories of our taxonomy, grouped by dimension (Business Logic, Security, Interface, and Delegation). For each category, we showed one function-comment
pair labeled with it, together with a brief description of the inconsistency (the complete survey is available in our replication
package~\cite{dataset}). The examples were selected randomly among the pairs assigned to that category by both coders, as the
most representative pair according to the coders, with a length that could be read in a few minutes. Participants rated the coders' labeling on a 5-level
Likert scale, \textit{e.g.,} ``Does the CCI category accurately represent the
nature of the inconsistency?''. They then selected all the negative effects that the inconsistency may have when reading the function from a predefined set of
nine options: vulnerability exposure, test/debug difficulty, wrong contract interaction, obsolete or faulty code cloning, lack of trust, loss of money,
waste of gas, violations of the immutability of the deployed code, and increased complexity in the learning phase of automated tools. The set was derived from
the consequences reported in prior
work~\cite{cheng2024characterizing,li2025trust} and the authors' experience in SC development and auditing, and participants could add further effects through
an \textit{Other} field. In the last section, participants could provide, through free-text fields, comments on the completeness of the taxonomy and on possible refinements, such as merging or removing categories. Two authors jointly analyzed these answers in plenary sessions, grouping the comments by topic and discussing them until reaching consensus.

We targeted developers and researchers with expertise in SCs and Solidity, reached through convenience sampling, as done in other SE domains to assess constructed knowledge~\cite{bi2020empirical,arnaoudova2016linguistic,salzano2026empirical}.
We sent personalized invitation emails to 50 people encouraging them to share the survey with other experts in the field. The survey was administered through Google Forms, kept open for two
weeks, and collected anonymously: we did not collect names, email addresses, or any identifying information, and participants were informed of this and of the
use of the data for research purposes only. We obtained 16 responses (a response rate of 32\% with respect to the 50 invitations, which does not account for the people reached through sharing), of which 11 are developers, and five are
researchers. On average, respondents declared five years of development experience and two years of SC development.

Last but not least, to systematically evaluate our proposed taxonomy, we also conducted a manual mapping of our categories to the closest corresponding concepts in three traditional software~\cite{large-scale,rani2021identify,jabrayilzade2024taxonomy}, and two SC taxonomies~\cite{rosa2025and,ebrahimi2023self}. The analysis was conducted by two coders independently (each coder
tried to create a mapping between existing categories and ours). When performing the mapping, we considered the possibility of assigning our categories to multiple categories in existing taxonomies or vice versa. In other
words, the mapping is not one-to-one. Similarly to what was done in the previous steps, the coders in a plenary session meeting double-checked all the mapping and used a third coder as moderator to solve disagreements. 

\section{Results and Analysis}
\label{sec:results}
\begin{figure*}[t]
    \centering
    \includegraphics[width=.9\textwidth]{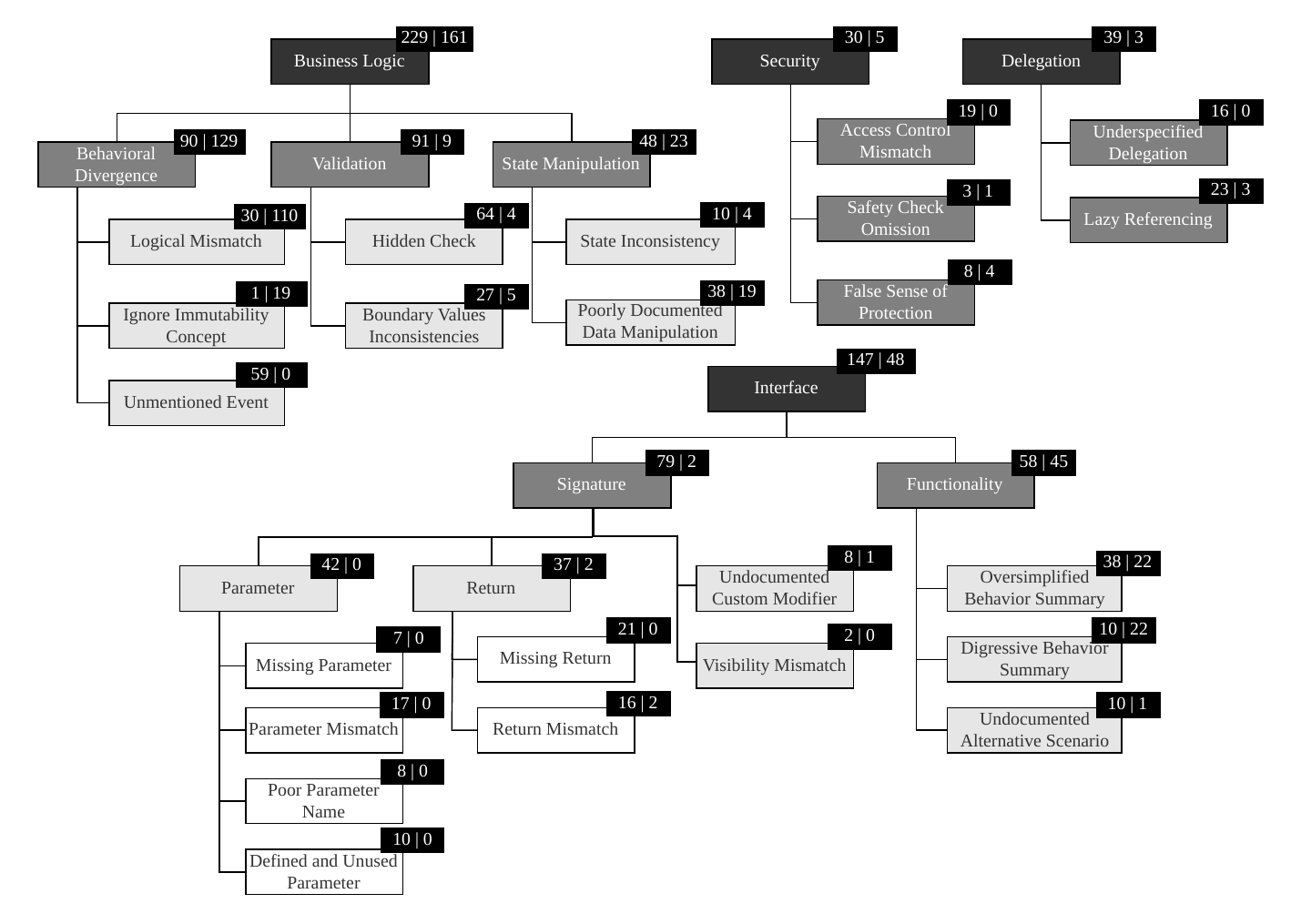}
    \caption{Taxonomy of code-comment inconsistencies in Solidity smart contracts.}
    \label{fig:comment-taxonomy}
\end{figure*}

Fig.~\ref{fig:comment-taxonomy} presents the hierarchical CCIs taxonomy, structured according to the four dimensions established in Section~\ref{sec:construct}. For each level, the figure reports the distribution of identified inconsistencies across both function header-comment and inline-comment pairs. All four dimensions occur in both comment types. What differs between the two is the distribution of the inconsistencies across
categories, not the set of inconsistency types. Some categories are observed only, or almost only, in header comments (\textit{Access Control Mismatch}, \textit{Unmentioned Event}, and the \textit{Signature} sub-categories), which is consistent with the role of headers as documentation of the function's callable interface and externally observable effects. Inline comments, instead, concentrate on categories related to the implemented logic, such as
\textit{Logical Mismatch}, where developers document rationales and assumptions about the code. We therefore interpret these findings as different patterns across comment types, rather than as inconsistency types exclusive to one of them.

\subsection{Smart Contract CCIs Taxonomy}

In the following, for each dimension, we will discuss the categories and sub-categories together with concrete qualitative examples by highlighting their negative effects, as also pointed out by our survey respondents. Last, but not least, we will also discuss the results of the validation done as per the survey respondents.


\subsubsection{\textbf{Business Logic} (390 instances)} captures inconsistencies misleading readers about the SC operational semantics.   
We have identified three categories of CCIs belonging to this dimension related to (i) the conditions under which a function can be executed, \textit{i.e.,} \textit{Validation}, (ii) the way contract state is manipulated, \textit{i.e.,} \textit{State Manipulation}, and (iii) the implemented behavior, \textit{i.e.,} \textit{Behavioral Divergence}.

The \textit{Validation} category is further specialized into \textit{Hidden Checks} and \textit{Boundary Values Inconsistencies}.
As regards the former, omitting significant validation logic from the documentation causes unexpected transaction reverts and failures during function integration, resulting in wasted gas. The latter is one of the negative effects mentioned by 8 out of 16 respondents to our survey, together with wrong contract interaction (9 respondents). As an example, while the comment for \texttt{isApprovedForAll} \cite{etherscan_0x4dec0c7f39ef5f4011993753d069c0edb42d8e17} only mentions checking a special approval list, the code forces the transaction through two additional hidden checkpoints, \texttt{registryInitialized} and \texttt{creatorRegistryStore}. Specifically, if uninitialized, the function reverts and wastes user gas, otherwise, the extra registry lookup permanently increases transaction fees. 
The \textit{Boundary Values Inconsistencies}, instead, occur when documented constraints diverge from the code. In SCs, these discrepancies are dangerous because they may mask critical edge-case issues like off-by-one errors. Vulnerability exposure is one of the highly mentioned negative effects from our respondents (7) together with loss of money (9) and lack of trust (7). A concrete example is  \texttt{setBuyFees}~\cite{etherscan_0x3aaee9963fc6b2fe485246bd6e3e77ef488a9f96} function implementing an inclusive inequality ($totalBuyFee \leq 100$) despite the comment specifying a strict lower-than-100 bound, allowing a 100\% transaction-draining fee defeating the documented guarantee that a non-zero residual amount is always preserved. 

\textit{State Manipulation} refers to documentation mismatches regarding how a function interacts with or modifies SC data (71 instances). It is specialized into \textit{State Inconsistency}, where the comment and code disagree on state mutations~(function \texttt{setSwapThresholdBasisPoints} \cite{etherscan_0x9dfb34cfb4e44998817609ef69b38ab18dbb1690}), and \textit{Poorly Documented Data Manipulation}, where the comment completely omits relevant state updates. An erroneous or lacking state update in the comment may directly affect assets, permissions, or protocol accounting. This is exacerbated considering that SCs are in charge of managing valuable stakes~\cite{li2025trust, jiang2026decentralized}. As also highlighted in our survey results, these CCIs may have a negative impact on the vulnerability exposure (9) but also on wrong contract interaction (7) and loss of money (6). As an example, the comment for \texttt{processNetworkFees}~\cite{etherscan_0xe331821bc94187c2649e932810a60204699d45cb} claims it only computes and transfers fees, masking a mutation to the persistent variable \texttt{$\_reserveBalancesProduct$}. This omission obscures critical financial side effects if the variable is subsequently used to compute liquidity or pricing invariants. 

\textit{Behavioral Divergence} with 219 instances accounts for divergent behavior between documentation and implementation. It is specialized into three sub-categories: \textit{Logical Mismatch}, \textit{Ignore Immutability Concept}, and \textit{Unmentioned Event}. \textit{Logical Mismatch} mostly occurs in inline comments where developers document rationales and assumptions of the implemented logic. These inconsistencies may increase the vulnerability exposure of the contract, however, only 4 respondents declared this as a negative effect. As an example, in \texttt{$\_addLiquidityToVault$}~\cite{etherscan_0x216e5861faea8e1e95e605a87537dc1237dde057}, the comment falsely implies the locked amount is parameter-controlled by \texttt{$lpTokens\_$}; however, the code locks the entire contract balance, misleading readers about the vault's core mechanics and compromising its intended protection. \textit{Ignore Immutability} includes comments that state or presuppose that the function's behavior will be corrected, completed, or updated later (\textit{e.g.,} ``TODO'' notes about future fixes), while the code is deployed on an immutable ledger and cannot be patched in place, barring explicit upgradeability patterns (function
\texttt{redeem\_fee}~\cite{etherscan_0x2397321b301b80a1c0911d6f9ed4b6033d43cf51}). Although such comments resemble Self-Admitted Technical
Debt~\cite{ebrahimi2023self}, they differ in what is admitted: SATD acknowledges a known sub-optimality to be repaid, whereas here the developer does not acknowledge, and apparently overlooks, that the planned fix is unreachable once the contract is deployed. The inconsistency thus lies in the contradiction with the deployment constraints of the contract, not in the declared debt. A reader relying on the comment expects a future correction that will never occur, and
may build incorrect assumptions about token distribution, initial liquidity, and economic behavior at launch. Comments that merely contain commented-out code were not labeled as CCIs.  
Last but not least, \textit{Unmentioned Event}, only observed in header comments (59 instances), includes cases where there is an omission of event-related effects relevant to the observable behavior of the contract. A concrete example can be found in \texttt{setSwapThresholdBasisPoints}~\cite{etherscan_0x9dfb34cfb4e44998817609ef69b38ab18dbb1690} where the documented intent omits the \texttt{AutoSwapThresholdUpdated} event emission, masking a critical off-chain state synchronization point. This omission will negatively affect protocol integration and obscure essential transparency trails required for tracking operational risk. 

\begin{figure}[t]
    \centering
    \includegraphics[width=.9\linewidth]{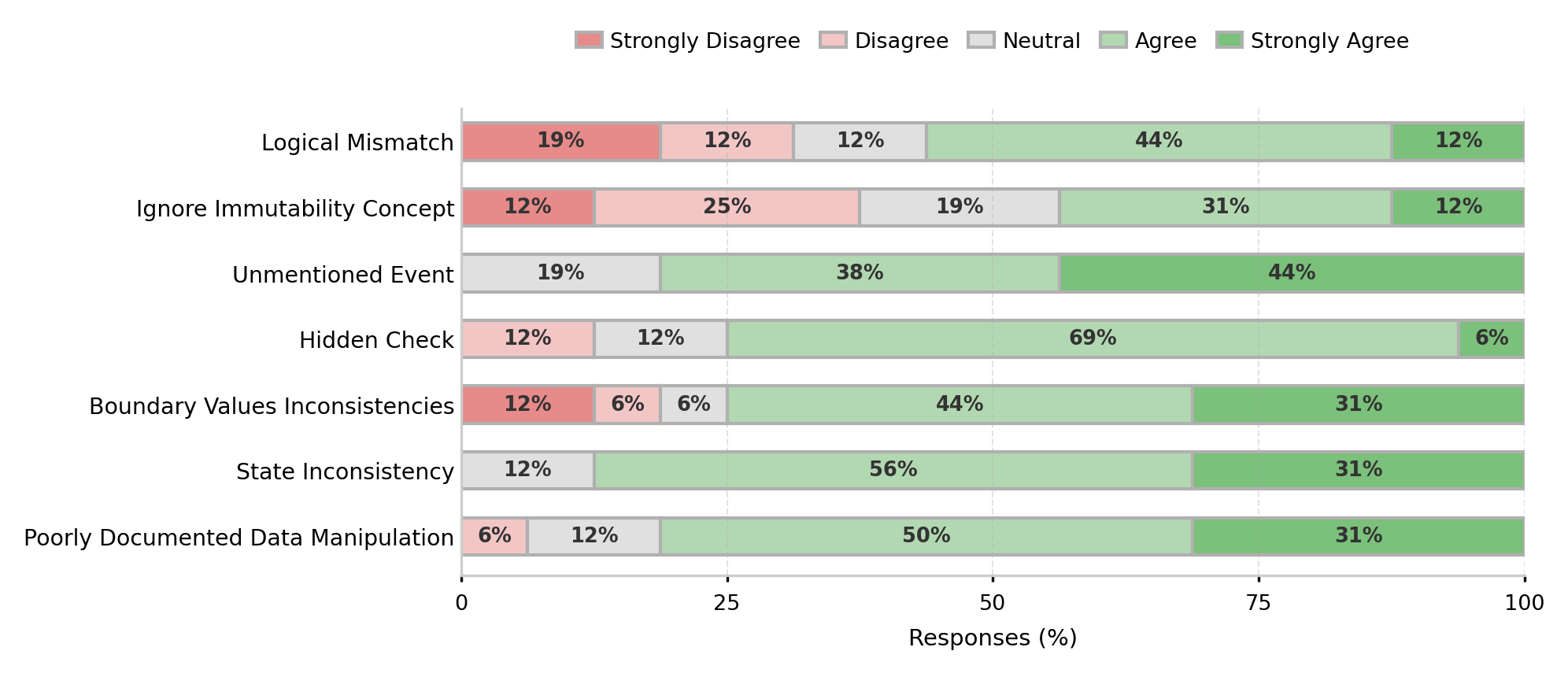}
    \caption{Results of CCIs classification - Business Logic}
    \label{fig:business}
    \vspace{-4mm}
\end{figure}

As shown in Fig.~\ref{fig:business}, looking at the validation results obtained through the survey, agreement exceeds disagreement across nearly all sub-categories, except for \textit{Ignore Immutability} and \textit{Logical Mismatch}. While junior developers largely dismissed these two categories as harmless theoretical discrepancies, the four most experienced domain experts unanimously validated our definitions. 

\subsubsection{\textbf{Security} (35 instances)} captures inconsistencies in the protective mechanism of the SC that may induce a false sense of security. It is organized into three categories dealing with \textit{Access Control Mismatch}, \textit{Safety Check Omissions}, and explicit or implicit guarantees about the conditions under which an operation is considered secure, \textit{i.e.,} \textit{False Sense of Protection}. 

Observed only in header comments in our sample (19 instances), \textit{Access Control Mismatch} covers inconsistencies between documented execution permissions and the access constraints enforced by the code. Unlike conventional systems, SC code is fully transparent and immutable upon deployment, meaning that an access control mismatch cannot be easily patched. Furthermore, the atomic nature of blockchain transactions allows attackers to instantly exploit these unprotected entry points with massive financial leverage, resulting in irreversible protocol liquidation. Indeed, vulnerability exposure and lack of trust (9 respondents) were the most frequently cited negative effects.  An interesting example to discuss, function  \texttt{setBaseMetadataURI}~\cite{etherscan_0x6300dbf3bf7de8c341ca09f5db86a65d69cb68d6}, exposes the user to the denial of service (DoS) vulnerability by performing an expensive operation to validate access by emitting consecutive tracking events. Specifically, expanding whitelist drives the hidden access check costs beyond the block gas limit, wasting user gas upfront and permanently bricking the function.  

Unlike \textit{Hidden Check}, \textit{Safety Check Omission} (4 instances) specifically involves unmentioned validations that directly impact operational safety, such as checks for exceptional conditions or unsafe states. 9 respondents reported as negative effects of this inconsistency the lack of trust in the contract, while 8 highlighted the risk of vulnerability exposure. 

The \textit{False Sense of Protection}, somehow complementary to the previous category, includes 12 instances where the documented protection mechanism is far more robust and stringent compared to the one adopted in the concrete implementation. As also pointed out by 9 out of 16 respondents, this inconsistency may increase the vulnerability exposure. As an example, while the documentation for \texttt{decreaseAllowance}~\cite{etherscan_0xbb0ca34c412e1f0fb39dede889c0f4645c8ebd71} reports that it is intended to mitigate the classic ERC-20 front-running race condition, looking into the code, we found that it completely fails to protect the owner's intent to reduce exposure. Indeed, by forcing a hard revert on the owner's transaction after the drain occurs, the flaw allows an attacker to walk away with the maximum funds until the transaction fails.  

\begin{figure}[t]
    \centering
    \includegraphics[width=.9\linewidth]{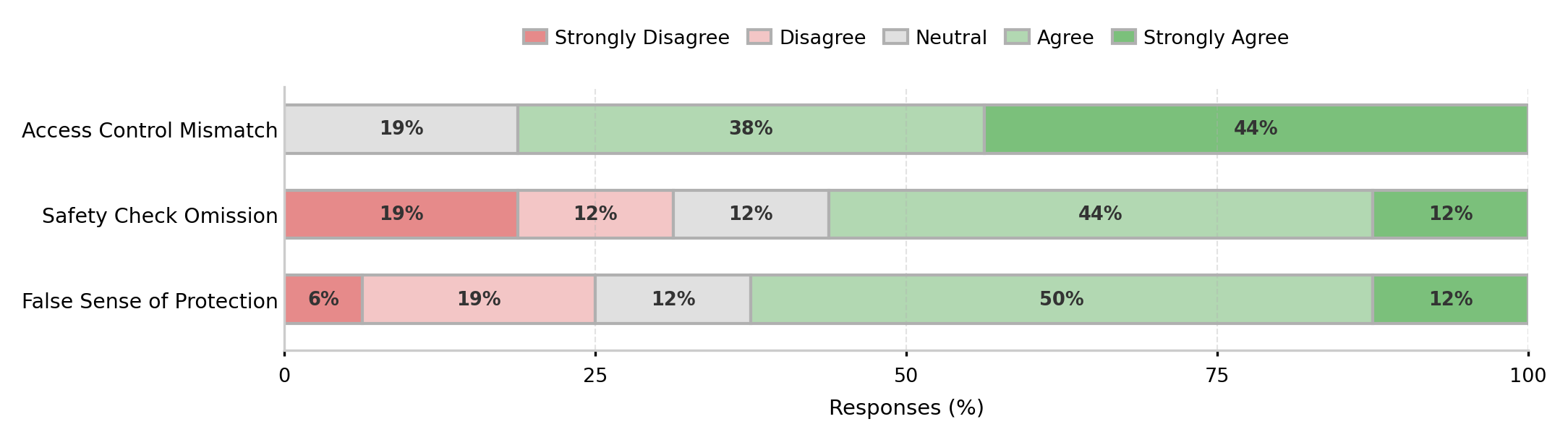}
    \caption{Agreement level from survey for the Security Dimension}
    \label{fig:security}
    \vspace{-4mm}
\end{figure} 

As shown in Fig. \ref{fig:security}, survey respondents lean heavily toward agreement (green) over disagreement (red), meaning that respondents recognize these inconsistencies as concrete security risks able to introduce vulnerabilities, as well as to mislead developers.

\subsubsection{\textbf{Interface} (195 instances)} captures inconsistencies in public-facing contract structures, similarly to conventional systems. However, 
since header comments are the primary documentation means for SC users and developers interacting with them \cite{cheng2024characterizing}, their correctness and completeness are of paramount importance. This dimension accounts for two categories: \textit{Signature}, including inconsistencies between the documented interface and its concrete declaration, and \textit{Functionality}, accounting for inconsistencies between the documented intent and the concrete behavior of the function. 

The \textit{Signature} category is specialized into four sub-categories dealing with Parameters, Return, Modifier and Visibility. As shown in Fig. \ref{fig:comment-taxonomy}, these inconsistencies occur almost exclusively in header comments (79 of 81 instances), where developers use NatSpec annotations to document the function's callable interface. \textit{Parameter}-related inconsistencies are the most common (42) and include cases where a parameter is (i) missing from the documentation, (ii) described with an incorrect meaning, (iii) poorly named, or (iv) documented despite not being used by the implementation. Such inconsistencies may affect how external users and developers interact with the function. When surveyed about the negative impacts of these inconsistencies, respondents most frequently cited incorrect contract interaction. However, regarding defined but unused parameters, 7 respondents highlighted that this specific flaw increases vulnerability exposure. The \textit{Return} sub-category mirrors the previous interface-level risk, capturing discrepancies in documented output behavior.
It is further specialized into: \textit{Missing Return}, omitted return values in documentation, and \textit{Return Mismatch}, documented return values that conflict with the implementation. As an example of the former, \texttt{delegates}~\cite{etherscan_0xa4cb0dce4849bdcad2d553e9e68644cf40e26cce} is a \texttt{view} function returning the delegatee of a given address, whose comment only states ``Delegate votes from \texttt{msg.sender} to
\texttt{delegatee}''. Since the comment describes a state-changing action and does not mention any output, a reader would expect a delegation to be performed rather than an address to be returned. Since in SCs return values communicate critical outcomes, balances, or status flags, a misleading description may propagate incorrect assumptions directly to interacting protocols, front-ends, and off-chain systems. Indeed, wrong contract interaction is the effect voted for the most by our survey respondents (8 out of 16). 
\textit{Undocumented Custom Modifier} includes comments omitting the description of non-standard modifiers, such as \texttt{notDuringAutoswap} used as a custom state guard in function \texttt{rescueETH} \cite{etherscan_0xdf45d4ddc91fb8652e3964b0b594f51be94af351}, influencing how the function is executed. Specifically, the modifier aims at preventing the execution of the rescue function if an automated swap is currently in progress. However, this behavior is completely undocumented, introducing significant operational risks by masking state-dependent execution constraints. Last but not least, \textit{Visibility Mismatch}, includes instances where the documented accessibility of a function does not match the context in which it can be executed, such as function \texttt{\_processSupplyParams}~\cite{etherscan_0x9b75e7dd9c4e382209f06437d9daa45c36acca15}. Despite being less frequent than parameter or return mismatches, these sub-categories critically define a function's caller restrictions, execution constraints, and implicit preconditions \cite{fang2023beyond, iuliano2026smart}. 

The \textit{Functionality} category, with 103 instances, is specialized in three sub-categories: \textit{Oversimplified Behavior Summary}, \textit{Digressive Behavior Summary}, and \textit{Undocumented Alternative Scenario}. As suggested by the name, the former captures comments that reduce a complex multi-stage function to a generic or overly narrow description. In these cases, the documented intent is not necessarily wrong, while it may hide relevant details that may help users better understand the behavior, such as gas consumption. As an example, the NatSpec of the function \texttt{processNetworkFees} \cite{etherscan_0xe331821bc94187c2649e932810a60204699d45cb}, describes an isolated asset-transfer event, completely omitting the mutation of the global invariant (\texttt{$\_reserveBalancesProduct$}), obscuring downstream accounting disruptions and financial risks from auditors. The negative effects highlighted by our survey respondents are directed towards lack of trust (8) and wrong contract interaction (5). Differently from the previous sub-category, \textit{Digressive Behavior Summary} captures comments that focus more on detailing auxiliary behavior without detailing the core functionality (\textit{e.g.,} \texttt{buy} \cite{etherscan_0x067eaee06cd02a904a4d87f1b5711383fb939264}). Lastly, the \textit{Undocumented Alternative Scenario}, is complementary to the other two since it includes comments that describe a main execution path, while omitting relevant conditional branches or alternative outcomes. This is highly critical in SCs, where different branches may lead to different transfers, reverts, state updates, or emitted events. As an example, function \texttt{setSwapThresholdBasisPoints}~\cite{etherscan_0x9dfb34cfb4e44998817609ef69b38ab18dbb1690} defines \texttt{$swapThresholdBasisPoints\_$} as a value in ``basis points'' (implicitly bounded at $10,000$), however the implementation accepts a \texttt{uint16}
 without input validation, introducing a critical undocumented alternative scenario: what does it happen if an owner sets the threshold up to $65,535$? Subsequent calculations relying on this threshold will trigger arithmetic overflows or logical failures, bricking the autoswap mechanism and disrupting protocol liquidity management. 

\begin{figure}[t]
    \centering
    \includegraphics[width=.9\linewidth]{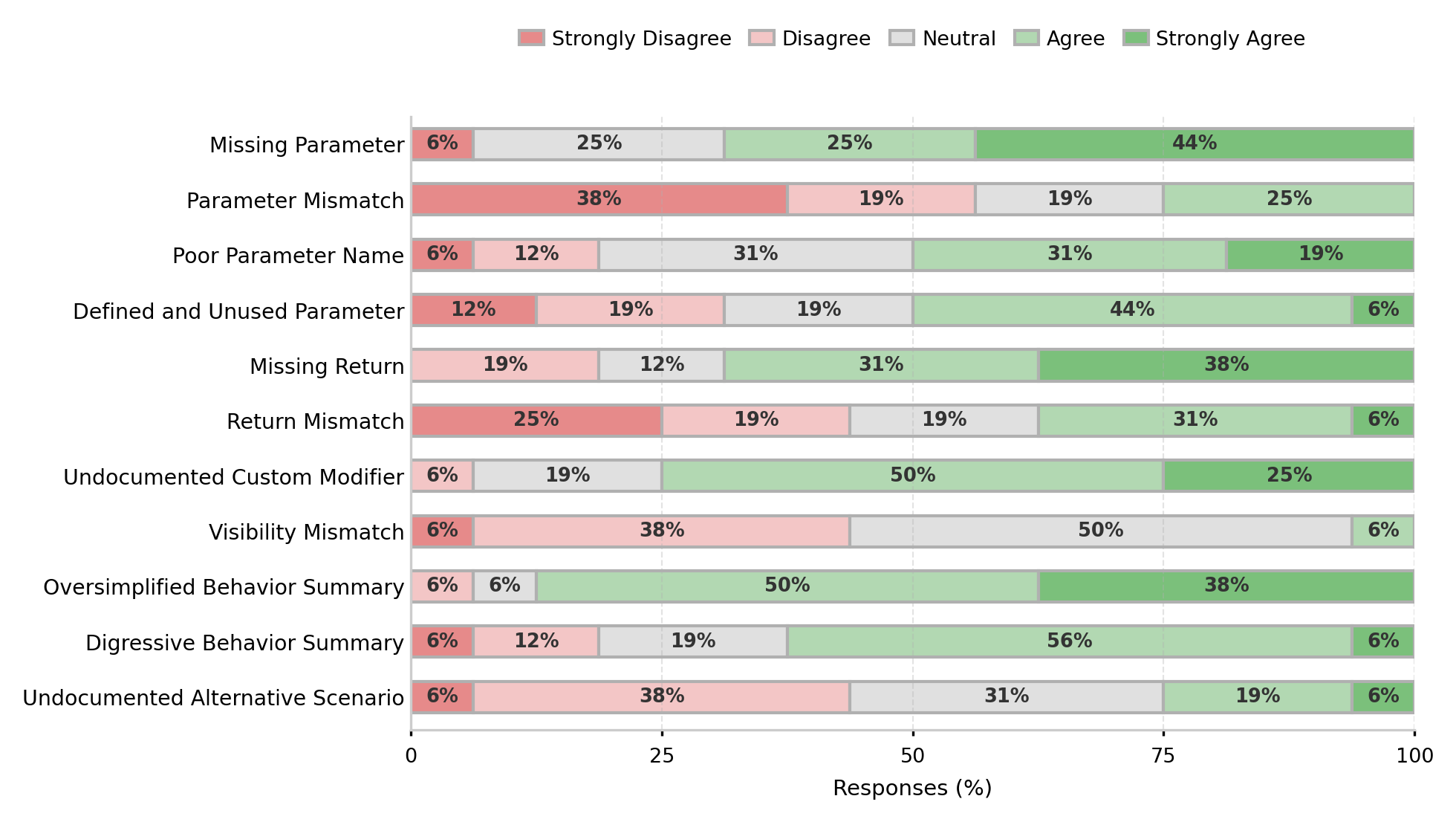}
    \caption{Agreement level from survey for the Interface Dimension}
    \label{fig:interface}
    \vspace{-4mm}
\end{figure} 

As shown in Fig. \ref{fig:interface}, consensus varies across the sub-categories. Specifically, for 4 out of the 11 leaf nodes, the level of disagreement exceeds agreement. Closer inspection reveals that junior developers (our respondent majority) largely dismissed simple mismatches mirroring conventional system perspectives, failing to recognize that code-comment discrepancies in the SC domain may create flawed assumptions that can result in critical operational failures.

\subsubsection{\textbf{Delegation} (42 instances)} captures documentation discrepancies regarding a function's reliance on logic executed elsewhere. This is common in Solidity SCs, where functions often rely on inherited implementations, internal helper functions, overridden methods, library calls, or interface specifications~\cite{ebrahimi2024large}. It is made up of two categories: \textit{Underspecified Delegation}, where the comment details a behavior only partially implemented, while omitting critical constraints hidden in the delegated logic, \textit{e.g., }function \texttt{burn}~\cite{etherscan_0x6cfe910c6c86fa1c47623652b40f2fd0afec24c1}; and \textit{Lazy Referencing}, where the comment merely redirects the reader to an external specification, while the implementation introduces additional unnoticed behaviors or constraints. As regards the latter, we found many instances where the developer simply demands an external implementation without clarifying what happens when using the function. As an example, function \texttt{safeTransferFrom}~\cite{etherscan_0x265353152cdf1db4f00994a5e4113d7b4aaaa4a1} uses a \texttt{payable} modifier but lazily abstracts it as merely ``enforcing OpenSea's operator filter'', omitting why the transfer accepts ether, where those funds go, or if payment is mandatory. The inconsistency requires attention since the comment masks hidden financial side effects from auditors, and risks unexpected user financial loss due to unhandled or trapped ether payments. 
This is particularly important in SCs since inherited and delegated behavior can determine whether a function transfers assets, updates persistent state, or enforces security-relevant constraints~\cite{li2026ccihunter}. Survey respondents confirm this by highlighting as negative effects vulnerability exposure (8), other than wrong contract interaction (9) and loss of money~(5). 

\begin{figure}[t]
    \centering
    \includegraphics[width=.9\linewidth]{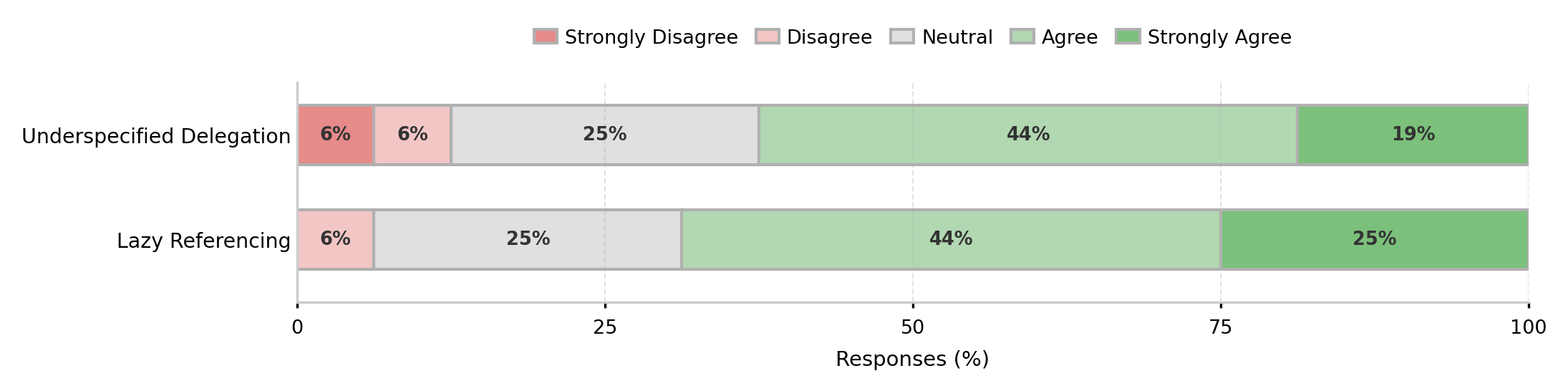}
    \caption{Agreement level from survey for the Delegation Dimension}
    \label{fig:delegation}
    \vspace{-4mm}
\end{figure} 

Differently from the previous cases, as depicted in Fig. \ref{fig:delegation}, respondents are mostly in agreement with our categorization.

\subsection{Mapping of the Proposed Taxonomy With Prior Literature}

\begin{table*}[htb!]
\centering
\caption{Mapping of the Proposed Taxonomy Against Prior Literature}
\label{tab:taxonomy_mapping}
\scriptsize
\renewcommand{\arraystretch}{1.3}
\begin{tabularx}{\textwidth}{@{} c 
  >{\raggedright\arraybackslash\hsize=1.45\hsize}X   
  >{\raggedright\arraybackslash\hsize=0.9\hsize}X  
  >{\raggedright\arraybackslash\hsize=0.7\hsize}X  
  >{\raggedright\arraybackslash\hsize=1\hsize}X   
  >{\raggedright\arraybackslash\hsize=0.7\hsize}X  
  >{\raggedright\arraybackslash\hsize=1\hsize}X  
@{} }
\toprule
\textbf{Dim.} & 
\textbf{Category} & 
\textbf{Ebrahimi et al.~\cite{ebrahimi2023self}} & 
\textbf{Rosa et al.~\cite{rosa2025and}} & 
\textbf{Wen et al.~\cite{large-scale}} & 
\textbf{Rani et al.~\cite{rani2021identify}} & 
\textbf{Jabrayilzade et al.~\cite{jabrayilzade2024taxonomy}} \\
\midrule

\multirow{7}{*}{\rotatebox[origin=c]{90}{\textbf{Business Logic}}} 
& Hidden Check & --- & Add require, Assert & To document an if condition / switch-case & Completeness & --- \\
& Boundary Values Inconsistency & Unbounded mass operation & Statement-level change & --- & Correctness & Misleading \\
&  State Inconsistency & --- & Statement-level change & --- & Correctness & Misleading \\
&  Poorly Documented Data & Insufficient / missing docs & Statement-level change & --- & Accuracy & --- \\
&  Logical Inconsistency & --- & Statement-level change & --- & Correctness & Misleading \\
&  Ignore Immutability & Incomplete requirements & Remove code & Match updated code implementation & --- & Task \\
&  Unmentioned Event & Insufficient / missing docs & Add event & --- & Correctness & --- \\
\midrule

\multirow{3}{*}{\rotatebox[origin=c]{90}{\textbf{Security}}} 
& Access Control Inconsistency & --- & Modifiers & --- & Correctness & --- \\
& Safety Check Omission & Insufficient / missing docs & --- & --- & Completeness & --- \\
& False Sense of Protection & --- & --- & --- & Trustworthiness & --- \\
\midrule

\multirow{11}{*}{\rotatebox[origin=c]{90}{\textbf{Interface}}} 
&  Missing Parameter & Insufficient / missing docs & Identifier & Explain attribute representation & Completeness & --- \\
&  Parameter Inconsistency & --- & Identifier & Wrong method parameter description & Correctness & Misleading \\
&  Poor Parameter Name & Naming smell & Identifier & Specify parameter meaning / unusual name & --- & --- \\
&  Defined/Unused Parameter & --- & Identifier & --- & --- & --- \\
&  Missing Return & Insufficient / missing docs & Identifier & Detail return value & Completeness & --- \\
&  Return Inconsistency & --- & Identifier & --- & Correctness & Misleading \\
&  Undocumented Custom Modifier & Insufficient / missing docs & --- & --- & Completeness & --- \\
&  Visibility Inconsistency & --- & Modifiers & --- & Correctness & --- \\
&  Oversimplified Behavior Summary & Insufficient / missing docs & Comments & --- & Conciseness & Vague \\
&  Digressive Behavior Summary & Unclear Design & Comments & Make comment more concise & Understandability & Irrelevant / Non-local \\
&  Undocumented Alternative Scenario & Insufficient / missing docs & Comments & Misleading description of behavior & Completeness & --- \\
\midrule

\multirow{2}{*}{\rotatebox[origin=c]{90}{\textbf{Delegation}}} 
& Underspecified Delegation & Insufficient / missing docs & Import, Proxy receiver & Warn about specific API usage & Conciseness & --- \\
& Lazy Referencing & Non-future-proof code & --- & Update due to framework / lib changes & Up-to-datedness & Commented-out code \\
\bottomrule
\end{tabularx}
\end{table*}

To systematically evaluate our proposed taxonomy, we conducted a manual mapping of our categories to the closest corresponding concepts in three traditional software and two SC taxonomies, whose results are summarized in  Table~\ref{tab:taxonomy_mapping}. The table shows a high overlap. However, a deeper analysis of the individual columns reveals severe limitations within the compared works, highlighting the need for our taxonomy tailored to the SC domain. 

Traditional software taxonomies (Wen et al.~\cite{large-scale}, Rani et al.~\cite{rani2021identify}, and Jabrayilzade et al.~\cite{jabrayilzade2024taxonomy}) are too high-level, lacking specialization, mostly because they are designed for general-purpose software (\textit{e.g.,} Java or C++). Specifically, Rani et al. merge security, logic, and visibility inconsistencies into the \textit{Correctness} category. Similarly, Jabrayilzade et al. consider distinct operational deviations as \textit{Misleading} code smells~\cite{jabrayilzade2024taxonomy}. Lastly, Wen et al. classify complex validations and behavior shifts through purely descriptive intent, such as \textit{To document an if condition} or \textit{Due to misleading description of code behavior}.
Smart contract-specific studies, \textit{i.e.,} Ebrahimi et al.~\cite{ebrahimi2023self} and Rosa et al.~\cite{rosa2025and}, share with us only the domain with different perspectives, such as repository maintenance and Self-Admitted Technical Debt. Specifically, Ebrahimi et al. use the generic \textit{Insufficient/missing documentation} as an umbrella for several risks, such as \textit{missing parameters}, \textit{undocumented custom modifiers}, and \textit{omitted safety checks}~\cite{ebrahimi2023self}. Rosa et al., instead, classify several operational flaws, \textit{e.g.,} \textit{boundary checks}, \textit{state logic updates}, and \textit{logical inconsistencies}, as a \textit{Statement-level change} or an \textit{Identifier} revision~\cite{rosa2025and}. 

Moving to a dimensional analysis, the mapping highlights critical blind spots. Starting from the \textit{Business Logic} dimension, existing works ignore the critical context of immutable blockchain transitions. A critical state storage modification, a skipped validation gate, or a basic misunderstanding of code immutability is reduced by existing literature to a generic syntax edit or high-level correctness inconsistencies. As for the \textit{Security} dimension, severe vulnerabilities, such as an \textit{Access Control Inconsistency}, are associated with minor typographical errors. The \textit{Interface} dimension, instead, exhibits the highest superficial overlap because standard API concepts (\textit{i.e.}, parameters and returns) are universally considered a source of inconsistency. However, in SCs, elements like custom modifiers act as strict, state-dependent security gates. Existing taxonomies completely miss this structural nuance, reducing undocumented modifiers or digressive behavioral summaries to generic missing text or \textit{Vague} comments.
Lastly, the \textit{Delegation} dimension exposes a total blind spot. Traditional frameworks provide no vocabulary for cross-contract trust assumptions, treating external calls as generic framework updates or basic syntax imports fails. 

\section{Implications}
\label{sec:discussion}
The empirical findings from our study reveal critical gaps in how CCIs are perceived, documented, and handled in the SC domain. 
Implications for \textit{practitioners}, which could either be SC developers or SC auditors and users, are:
\begin{itemize}
    \item \textbf{Treat comments as part of the deployed interface:} once a contract is deployed, its comments can no longer be fixed alongside its code, and they keep shaping how users, integrators, and auditors interact with it. Developers should therefore resolve CCIs before deployment, and auditors should include comment-code consistency in their review scope, prioritizing the Security and Delegation dimensions, whose inconsistencies are most directly tied to financial loss.
    \item \textbf{Accounting for Inline comments too:} while inconsistencies are more frequent in header comments, a substantial portion of the CCIs related to actual contract execution occur in inline comments, which expose local security rationales and safety checks. Ignoring them may introduce severe operational risks, including incorrect contract interactions, unexpected gas consumption, or direct financial loss.
    \item \textbf{Pay attention to delegated semantics :} our findings show that comments referencing inherited, delegated, or standardized behaviors very often mask functional deviations introduced in the actual implementation.  Developers must explicitly document local variations rather than letting generic, standard descriptions hide critical behavioral changes. 
    \item \textbf{Raise awareness of CCIs as potential vulnerabilities:} in our survey, junior respondents tended to perceive CCIs as harmless more often than senior ones. Although our sample does not allow us to generalize this observation, it suggests that awareness of the consequences of CCIs should be part of SC developer training: in the SC domain, where documentation defines interface boundaries and security assumptions, a mismatch has to be considered a potential vulnerability. 
\end{itemize}

Our empirical findings also have implications for \textit{researchers}: 

\begin{itemize}

    \item \textbf{Taxonomy-driven, security-aware detection:} fine-grained categories enable detection rules that coarse-grained taxonomies cannot express. For example, in one contract we inspected\footnote{\url{https://etherscan.io/address/0x7480cf39529ab04d4968495f1d6eb0d232bc4790\#code}}, a comment asserts a strict authorization check on the caller, while the code relies on \texttt{tx.origin} instead of \texttt{msg.sender}. A coarse taxonomy would label this case as a generic ``Correctness'' issue. Our taxonomy classifies it as both an ``Access Control Inconsistency'' and a ``False Sense of Protection'', \textit{i.e.}, a comment promising a security guarantee that the code does not provide. This combination maps to a concrete, checkable pattern: a comment claiming direct owner authorization paired with an authentication primitive that can be satisfied through an intermediate contract, exposing the protocol to phishing-relay attacks. In this sense, each category of our taxonomy can be turned into a signal that combines a claim extracted from the comment with a property of the code.
    \item \textbf{Development of automated CCI detectors:} there is a need to expand the scope of existing CCI detectors so to simultaneously consider both function headers, which mostly mislead readers about access restrictions and parameters, and inline comments, mostly hiding execution logic with the goal of reducing high false-negative rates regarding concrete behavioral flaws. 
    \item \textbf{Inject domain knowledge into LLM-based detectors and auditors:} LLM-based approaches are increasingly used both to detect misleading inline comments in general-purpose code~\cite{inlinesmells2025} and to infer developer intent from natural language when auditing SCs~\cite{sun2024gptscan}. However, the former do not account for SC-specific semantics, and the latter rely on comments to establish execution context, so misleading documentation can cause critical false negatives. Our taxonomy can serve as a domain-specific checklist to prompt or fine-tune such models, and researchers should develop strategies, such as multi-agent validation loops, that explicitly check for contradictions between code and comments before using the text as ground truth.
\end{itemize}

\section{Related work}
\label{sec:related}
In this section, we delve into the state of the art regarding code-comment ties, ranging from traditional software (see Section~\ref{sec:traditionalQuality}) to Smart Contracts (see Section~\ref{sec:SCQuality}).

\subsection{The traditional software legacy}
\label{sec:traditionalQuality}

Code-comment quality evaluation is a foundational challenge in software evolution and maintenance. 
To understand how code and comments diverge over time, Wen~et~al.~\cite{large-scale} conducted an empirical study on 1,500 Java projects. The authors manually examined 500 commits to establish an empirical taxonomy for inconsistencies occurring when code changes are not reflected in the documentation. Their main finding is the identification of some specific types of code modifications that are highly prone to triggering comment inconsistencies. While this work provided a foundation for our topic, its taxonomy focused primarily on structural and evolutionary maintenance rather than a semantic point of view.  

Rani~et~al.~\cite{decade}, conducted a comprehensive literature review 
spanning a decade of code-comment quality assessment research and 
synthesized a catalog of 21 distinct Quality Attributes that can be used for documentation evaluation. Moreover, they highlighted the need for a comprehensive code comment taxonomy aiming at a more suitable involvement of developer commenting practices. 

Different from other studies, Jabrayilzade~et~al.~\cite{jabrayilzade2024taxonomy} focused on inline comments. They manually labelled 2,447 inline comments across Java and Python projects, defined 11 distinct types of smells, and found that nearly half of inline comments exhibit technical debt, with a massive presence of useless, obvious comments. Building on this taxonomy, \c{C}a\u{g}lar~et~al.~\cite{inlinesmells2025} presented the first study that addresses both detection and repair of inline comment smells with LLMs. The authors extended the dataset of Jabrayilzade~et~al. by pairing the labelled comments with their code segments, and evaluated several LLMs under zero-shot and few-shot prompting. They found that few-shot prompts improve detection, with even lightweight models such as o3-mini achieving strong results, whereas zero-shot prompts are more effective for repair, which, however, risks overfitting and introducing new smells. Nonetheless, these works target general-purpose code and focus on comment quality smells (\textit{e.g.,} obvious or misleading comments) rather than on semantic inconsistencies between a comment and the implemented logic, leaving domain-specific settings such as SCs unaddressed.



\subsection{Documentation Inconsistencies in Smart Contracts}
\label{sec:SCQuality}

The consistency between code and documentation (\textit{e.g.,} code comments) is particularly relevant for smart contracts, as such programs, once deployed, are immutable and difficult to modify. Inaccurate comments may lead developers and users in the wrong direction, and developers and auditors may be misled, and thus, they can misunderstand the implemented business logic. 
A first effort was made by Ebrahimi~et~al.~\cite{ebrahimi2023self}, who analyzed 726k real-world Ethereum contracts for Self-Admitted Technical Debt (SATD). They established a taxonomy defining 6 major and 26 minor categories of debt based exclusively on instances where developers explicitly document suboptimal code or planned maintenance via comments like \texttt{//TODO} or \texttt{//FIXME}. 
However, SATD captures what developers explicitly acknowledge as pending work, and thus leaves undetected the inconsistencies that developers do not acknowledge, including those arising when such pending work is incompatible with
the immutability of the deployed contract. Rosa~et~al.~\cite{rosa2025and} instead made a qualitative analysis of 590 commits of 14 open-source Solidity repositories. They defined a dual taxonomy, categorizing historical commit modification patterns 
and underlying developer maintenance motivations. 
While valuable, their analysis is 
focused on the temporal evolution of git repositories, leaving the logical alignment of the resulting code-comment pairs unexplored.

Cheng~et~al.~\cite{cheng2024characterizing} conducted the first large-scale empirical study focused strictly on Ethereum Natural Language Specification Format (NatSpec) compliance. 
They characterized the ecosystem's baseline documentation health, revealing that 87\% of Smart Contract functions contain Comment Errors (CE). Crucially, their empirical findings proved that contracts with high CE densities suffer from lower transaction volumes and reduced user trust. As another outcome, they propose a taxonomy characterizing errors primarily through structural tag misalignments (\textit{e.g.,} confusing user-oriented \texttt{@notice} tags with developer-oriented \texttt{@dev} tags) and missing syntax. On the same thread, Sannini~et~al.~\cite{sannini2026silence} conducted a systematic manual study of 100 operational Solidity projects to investigate documentation practices, comparing high-transaction against low-activity niche contracts. 
They revealed a systemic deficiency of adequate documentation across the entire ecosystem, regardless of a contract's popularity.

Researchers have heavily focused on automated detection tools to catch discrepancies. Cheng et~al.~\cite{cheng2024characterizing} proposed \textit{CETerminator}, an LLM-driven framework based on corpus-based heuristics to automatically detect and repair mismatched parameters, return values, or notices.
Hao~et~al.~\cite{hao2023smartcoco} instead introduced \textit{SmartCoCo}, a rule-based verification tool. It extracts comment constraints and associates to code facts, allowing contextualized detection. A comment is flagged as inadequate only if it matches one of the specified mapping rules, suffering from a high rate of false positives. To overcome these, Li~et~al. proposed \textit{CCIHunter}, a learning-based approach for detecting CCIs in Solidity smart contracts~\cite{li2026ccihunter}. \textit{CCIHunter} targets two recurring characteristics of smart contract documentation: \textit{comment referencing}, where a function refers to documentation defined in a standard interface, and \textit{intention nesting}, where the behavior described by a comment is implemented in called functions. With these features, CCIHunter achieves high performance, but it excludes comments inside function bodies that describe implementation details. 

Despite manual and automated efforts, existing studies evaluate code-comment inconsistencies in terms of typos,  syntax compliance, and adherence to a subset of fixed rules. 
Our work fills the semantic gap by introducing a multi-dimensional taxonomy that captures CCIs that are not self-admitted by developers, \textit{i.e.,} inconsistencies between comments and code that are not flagged as technical debt.
By considering both public interface surface errors (\textit{Header Comments}) and internal pathway contradictions (\textit{Inline Comments}), our framework categorizes CCIs across four domain-specific blockchain dimensions (\textit{Business Logic, Security, Interface, and Delegation}) tailored to the immutable execution constraints of the EVM.

\section{Threats to validity}
\label{sec:threats}

 A potential threat to \textit{construct validity} concerns the selection procedure for sampling function-comment pairs for our analysis, specifically whether transaction counts accurately reflect a contract's relevance. We mitigated this by selecting an equal number of samples from each quartile of the transaction distribution. 
 Moreover, regarding how we collected the external agreement with our categorization through the survey, we used a 5-level Likert scale with a neutral option to limit randomness. 

Threats to \textit{internal validity} affect the extent to which the protocol followed to build the CCI taxonomy could have influenced our results. 
As explained in Section~\ref{sec:construct}, we used different countermeasures to limit subjectiveness, requiring multiple coders to independently inspect each function-comment pair. Furthermore, for the manual annotation used to verify the taxonomy saturation, we have also measured inter-rater agreement metrics to check for agreement by chance.  Concerning the definition of the taxonomy itself, we interleaved multiple iterations done by discussions of comments each author raised during each iteration. 

A potential threat to \textit{conclusion validity} relates to whether our taxonomy is comprehensive enough to capture all CCIs. While additional CCIs may exist, we mitigated this threat and verified data saturation by validating our taxonomy against a statistically significant sample of function-comment pairs not used during our initial step of taxonomy construction.

Lastly, a potential threat to \textit{external validity} concerns the generalizability of our findings beyond the analyzed SCs. Although our dataset is mined from real-world Solidity SCs deployed on Ethereum, which is the most used SC environment, and Solidity is the predominant language~\cite{wohrer2020domain}, the observed CCIs may not fully represent contracts deployed on other blockchains or written in other languages. 

\section{Conclusion}
\label{sec:conclusions}
This paper presents an empirical study of Code-Comment Inconsistencies (CCIs) in Solidity smart contracts, resulting in a domain-specific taxonomy of 10 categories, further specialized into 14 sub-categories, organized around four structural and semantic dimensions (\textit{Business Logic}, \textit{Security},
\textit{Interface}, and \textit{Delegation}). The taxonomy was built from the manual analysis of header and inline comments sampled from active Ethereum contracts, and validated with 16 practitioners. Our findings show that (i) header and inline comments share the same inconsistency types but exhibit
different distributions: header comments mostly mislead readers about the function interface and its externally observable effects (\textit{e.g.,} parameters, return values, emitted events, and access restrictions), while inline comments more often misrepresent the local execution logic, introducing flawed assumptions about the function's behavior; (ii) inconsistencies may lead to wrong assumptions about what a function does and the context in which it can be executed, with potential consequences such as vulnerability exposure, wasted
gas, and incorrect contract interactions, as indicated by our survey respondents; (iii) less experienced respondents tended to disagree with categories that resemble inconsistencies found in conventional systems, while the most experienced ones recognized their relevance in the smart contract
context, suggesting that their consequences in this domain may be
underestimated; and (iv) existing taxonomies of traditional software and smart contracts are too generic to capture the peculiarities of the blockchain domain, such as immutability, access control, and delegation. On top of these findings, we have distilled actionable insights for both practitioners and
researchers.

\begin{acks}
We gratefully acknowledge the study participants for their time, engagement and valuable feedback.
The authors used Grammarly and ChatGPT to improve the English and support the writing process, respectively. After using these tools/services, the authors reviewed and edited the content as needed and took full responsibility for the content of the article.
\end{acks}

\balance
\bibliographystyle{ACM-Reference-Format}
\bibliography{biblio}

@inproceedings{inlinesmells2025,
  title={Automated Inline Comment Smell Detection and Repair with Large Language Models},
  author={{\c{C}}a{\u{g}}lar, Hatice K{\"u}bra and {\c{C}}a{\u{g}}lar, Semih and T{\"u}z{\"u}n, Eray},
  booktitle={2025 40th IEEE/ACM International Conference on Automated Software Engineering (ASE)},
  pages={1008--1019},
  year={2025},
  organization={IEEE}
}

@book{krippendorff2018content,
  title={Content analysis: An introduction to its methodology},
  author={Krippendorff, Klaus},
  year={2018},
  publisher={Sage publications}
}

@article{cohen1960coefficient,
  title={A coefficient of agreement for nominal scales},
  author={Cohen, Jacob},
  journal={Educational and psychological measurement},
  volume={20},
  number={1},
  pages={37--46},
  year={1960},
  publisher={Sage Publications Sage CA: Thousand Oaks, CA}
}

@inproceedings{wohrer2020domain,
  title={Domain specific language for smart contract development},
  author={W{\"o}hrer, Maximilian and Zdun, Uwe},
  booktitle={2020 IEEE International Conference on blockchain and Cryptocurrency (ICBC)},
  pages={1--9},
  year={2020},
  organization={IEEE}
}

@book{groves2011survey,
  title={Survey methodology},
  author={Groves, Robert M and Fowler Jr, Floyd J and Couper, Mick P and Lepkowski, James M and Singer, Eleanor and Tourangeau, Roger},
  year={2011},
  publisher={John Wiley \& Sons}
}

@article{diaz23,
title={Applying inter-rater reliability and agreement in collaborative grounded theory studies in software engineering}, 
author={Díaz, Jessica and Jorge, Pérez and Carolina, Gallardo and Ángel, González-Prieto},
journal={Journal of Systems and Software},
volume={195},
pages={111520},
year={2023},
publisher={Elsevier}
}

@book{spencer2009card,
  title={Card sorting: Designing usable categories},
  author={Spencer, Donna},
  year={2009},
  publisher={Rosenfeld Media}
}

@inproceedings{yahmed2023deploying,
  title={Deploying deep reinforcement learning systems: A taxonomy of challenges},
  author={Yahmed, Ahmed Haj and Abbassi, Altaf Allah and Nikanjam, Amin and Li, Heng and Khomh, Foutse},
  booktitle={2023 IEEE international conference on software maintenance and evolution (ICSME)},
  pages={26--38},
  year={2023},
  organization={IEEE}
}

@article{pantiuchina2021developers,
  title={Why do developers reject refactorings in open-source projects?},
  author={Pantiuchina, Jevgenija and Lin, Bin and Zampetti, Fiorella and Di Penta, Massimiliano and Lanza, Michele and Bavota, Gabriele},
  journal={ACM Transactions on Software Engineering and Methodology (TOSEM)},
  volume={31},
  number={2},
  pages={1--23},
  year={2021},
  publisher={ACM New York, NY}
}

@article{seaman1999qualitative,
  title={Qualitative methods in empirical studies of software engineering},
  author={Seaman, Carolyn B.},
  journal={IEEE Transactions on software engineering},
  volume={25},
  number={4},
  pages={557--572},
  year={1999},
  publisher={IEEE}
}

@article{large-scale,
  title={A large-scale empirical study on code-comment inconsistencies},
  author={Wen, Fengcai and Nagy, Csaba and Bavota, Gabriele and Lanza, Michele},
  booktitle={2019 IEEE/ACM 27th International Conference on Program Comprehension (ICPC)},
  pages={53--64},
  year={2019},
  organization={IEEE}
}

@article{decade,
    author={Rani, Pooja and Blasi, Arianna and Stulova, Nataliia and Panichella, Sebastiano and Gorla, Alessandra and Nierstrasz, Oscar},
    title ={A decade of code comment quality assessment: A systematic literature review} ,
    journal={Journal of Systems and Software},
    volume={195},
    pages={111515},
    year={2023},
    publisher={Elsevier}
}

@article{arnaoudova2016linguistic,
  title={Linguistic antipatterns: What they are and how developers perceive them},
  author={Arnaoudova, Venera and Di Penta, Massimiliano and Antoniol, Giuliano},
  journal={Empirical Software Engineering},
  volume={21},
  number={1},
  pages={104--158},
  year={2016},
  publisher={Springer}
}

@article{bi2020empirical,
  title={An empirical study of release note production and usage in practice},
  author={Bi, Tingting and Xia, Xin and Lo, David and Grundy, John and Zimmermann, Thomas},
  journal={IEEE Transactions on Software Engineering},
  volume={48},
  number={6},
  pages={1834--1852},
  year={2020},
  publisher={IEEE}
}

@article{salzano2026empirical,
  title={An empirical analysis of vulnerability detection tools for solidity smart contracts},
  author={Salzano, Francesco and Antenucci, Cosmo Kevin and Scalabrino, Simone and Rosa, Giovanni and Oliveto, Rocco and Pareschi, Remo},
  journal={Empirical Software Engineering},
  volume={31},
  number={5},
  pages={143},
  year={2026},
  publisher={Springer}
}

@article{li2026ccihunter,
  title={CCIHunter: Enhancing Smart Contract Code--Comment Inconsistencies Detection via Two-Stage Pre-Training},
  author={Li, Ziwei and Wu, Jiajing and Wu, Zhiying and Tan, Dongcheng and Zou, Weipeng and Jiang, Zigui and Zhen, Yi and Zhang, Zheng and Zheng, Zibin},
  journal={ACM Transactions on Software Engineering and Methodology},
  volume={35},
  number={6},
  pages={1--28},
  year={2026},
  publisher={ACM New York, NY}
}

@article{sannini2026identifying,
  title={Identifying and Characterizing Semantic Clones of Solidity Functions},
  author={Sannini, Ermanno Francesco and Salzano, Francesco and Scalabrino, Simone and Oliveto, Rocco and Pareschi, Remo and Visaggio, Corrado Aaron and Di Sorbo, Andrea},
  journal={arXiv preprint arXiv:2604.26526},
  year={2026}
}

@article{jabrayilzade2024taxonomy,
  title={Taxonomy of inline code comment smells},
  author={Jabrayilzade, Elgun and Yurto{\u{g}}lu, Ayda and T{\"u}z{\"u}n, Eray},
  journal={Empirical Software Engineering},
  volume={29},
  number={3},
  pages={58},
  year={2024},
  publisher={Springer}
}

@inproceedings{hao2023smartcoco,
  title={Smartcoco: Checking comment-code inconsistency in smart contracts via constraint propagation and binding},
  author={Hao, Sicheng and Nan, Yuhong and Zheng, Zibin and Liu, Xiaohui},
  booktitle={2023 38th IEEE/ACM International Conference on Automated Software Engineering (ASE)},
  pages={294--306},
  year={2023},
  organization={IEEE}
}

@article{rosa2025and,
  title={Why and how developers maintain smart contracts},
  author={Rosa, Giovanni and Scalabrino, Simone and Mastrostefano, Stefano and Oliveto, Rocco},
  journal={Empirical Software Engineering},
  volume={30},
  number={3},
  pages={84},
  year={2025},
  publisher={Springer}
}

@article{ebrahimi2023self,
  title={Self-admitted technical debt in ethereum smart contracts: A large-scale exploratory study},
  author={Ebrahimi, Amir Mohammad and Oliva, Gustavo A and Hassan, Ahmed E},
  journal={IEEE Transactions on Software Engineering},
  volume={49},
  number={9},
  pages={4304--4323},
  year={2023},
  publisher={IEEE}
}

@inproceedings{cheng2024characterizing,
  title={Characterizing, detecting, and correcting comment errors in smart contract functions},
  author={Cheng, Yutong and Yang, Haowen and Li, Zhengda and Tian, Lei},
  booktitle={2024 IEEE International Conference on Software Services Engineering (SSE)},
  pages={282--292},
  year={2024},
  organization={IEEE}
}

@article{DocCon,
  title={Identifying solidity smart contract api documentation errors},
  author={Zhu, Chenguang and Liu, Ye and Wu, Xiuheng and Li, Yi},
  booktitle={Proceedings of the 37th IEEE/ACM International Conference on Automated Software Engineering},
  pages={1--13},
  year={2022}}

@inproceedings{durieux2020empirical,
  title={Empirical review of automated analysis tools on 47,587 ethereum smart contracts},
  author={Durieux, Thomas and Ferreira, Jo{\~a}o F and Abreu, Rui and Cruz, Pedro},
  booktitle={Proceedings of the ACM/IEEE 42nd International conference on software engineering},
  pages={530--541},
  year={2020}
}

@inproceedings{sannini2026silence,
  title={The Silence of the Comments: Patterns and Pitfalls in Smart Contract Code Documentation},
  author={Sannini, Ermanno Francesco and Simeone, Lucia and Visaggio, Corrado Aaron and Di Sorbo, Andrea},
  booktitle={2026 IEEE International Conference on Software Analysis, Evolution and Reengineering-Companion (SANER-C)},
  pages={1--10},
  year={2026},
  organization={IEEE}
}

@article{Buterin,
  author  = {Vitalik Buterin}, 
  title   = {A Next-Generation Smart Contract and Decentralized Application Platform.},
  journal = {white paper},
  year    = 2014,
}

@book{blockchain,
    author = {Ahmed Banafa},
    title = {Introduction to Blockchain Technology},
    publisher = {River Publishers},
    ISBN = 9781003426264,
    year = 2023
}

@article{StandardDocumentation,
  author={},
  journal={IEEE Std 26513-2010}, 
  title={IEEE Standard for Adoption of ISO/IEC 26513:2009 Systems and Software Engineering--Requirements for Testers and Reviewers of Documentation}, 
  year={2011},
  volume={},
  number={},
  pages={1-72},
  doi={10.1109/IEEESTD.2011.5712772}
}

@article{vacca2021systematic,
  title={A systematic literature review of blockchain and smart contract development: Techniques, tools, and open challenges},
  author={Vacca, Anna and Di Sorbo, Andrea and Visaggio, Corrado A and Canfora, Gerardo},
  journal={Journal of Systems and Software},
  volume={174},
  pages={110891},
  year={2021},
  publisher={Elsevier}
}

@article{vacca2024functional,
  title={Functional suitability assessment of smart contracts: A survey and first proposal},
  author={Vacca, Anna and Fredella, Michele and Di Sorbo, Andrea and Visaggio, Corrado A and Piattini, Mario},
  journal={Journal of Software: Evolution and Process},
  volume={36},
  number={7},
  pages={e2636},
  year={2024},
  publisher={Wiley Online Library}
}

@article{rani2021identify,
  title={How to identify class comment types? A multi-language approach for class comment classification},
  author={Rani, Pooja and Panichella, Sebastiano and Leuenberger, Manuel and Di Sorbo, Andrea and Nierstrasz, Oscar},
  journal={Journal of systems and software},
  volume={181},
  pages={111047},
  year={2021},
  publisher={Elsevier}
}

@article{Supply,
  author={Wang, Michael and Wu, Yong and Chen, Bruce and Evans, Melissa},
    title = {Blockchain and supply chain management: A new paradigm for supply chain integration and collaboration},
    journal = {Operations and Supply Chain Management },
    year = 2021
}

@article{li2025trust,
  title={Trust in a decentralized world: Data governance from faithful, private, verifiable, and traceable data feeds},
  author={Li, Meng and Chen, Yifei and Qiao, Yan and Ye, Guixin and Zhang, Zijian and Zhu, Liehuang and Conti, Mauro},
  journal={IEEE Transactions on Information Forensics and Security},
  year={2025},
  publisher={IEEE}
}

@article{jiang2026decentralized,
  title={Decentralized finance security: A survey of attacks, defenses, and open challenges},
  author={Jiang, Shan and You, Wenxin and Xuan, Shichang and Shen, Jiaxing},
  journal={High-Confidence Computing},
  pages={100383},
  year={2026},
  publisher={Elsevier}
}

@inproceedings{sun2024gptscan,
  title={Gptscan: Detecting logic vulnerabilities in smart contracts by combining gpt with program analysis},
  author={Sun, Yuqiang and Wu, Daoyuan and Xue, Yue and Liu, Han and Wang, Haijun and Xu, Zhengzi and Xie, Xiaofei and Liu, Yang},
  booktitle={Proceedings of the IEEE/ACM 46th international conference on software engineering},
  pages={1--13},
  year={2024}
}

@inproceedings{fang2023beyond,
  title={Beyond “protected” and “private”: An empirical security analysis of custom function modifiers in smart contracts},
  author={Fang, Yuzhou and Wu, Daoyuan and Yi, Xiao and Wang, Shuai and Chen, Yufan and Chen, Mengjie and Liu, Yang and Jiang, Lingxiao},
  booktitle={Proceedings of the 32nd ACM SIGSOFT International Symposium on Software Testing and Analysis},
  pages={1157--1168},
  year={2023}
}

@article{iuliano2026smart,
  title={Smart contract vulnerabilities, tools, and benchmarks: An updated systematic literature review},
  author={Iuliano, Gerardo and Di Nucci, Dario},
  journal={Journal of Systems and Software},
  pages={112788},
  year={2026},
  publisher={Elsevier}
}

@article{chen2021maintenance,
  title={Maintenance-related concerns for post-deployed Ethereum smart contract development: issues, techniques, and future challenges},
  author={Chen, Jiachi and Xia, Xin and Lo, David and Grundy, John and Yang, Xiaohu},
  journal={Empirical Software Engineering},
  volume={26},
  number={6},
  pages={117},
  year={2021},
  publisher={Springer}
}

@inproceedings{steidl2013quality,
  title={Quality analysis of source code comments},
  author={Steidl, Daniela and Hummel, Benjamin and Juergens, Elmar},
  booktitle={2013 21st international conference on program comprehension (icpc)},
  pages={83--92},
  year={2013},
  organization={Ieee}
}

@misc{etherscan_0x4dec0c7f39ef5f4011993753d069c0edb42d8e17,
  author       = {{Etherscan}},
  title        = {Smart Contract Source Code for Address 0x4dec0c7f39ef5f4011993753d069c0edb42d8e17},
  howpublished = {\url{https://etherscan.io/address/0x4dec0c7f39ef5f4011993753d069c0edb42d8e17\#code}},
  year         = {2026},
  note         = {Accessed: 2026-06-30}
}

@misc{etherscan_0xa4cb0dce4849bdcad2d553e9e68644cf40e26cce,
  author       = {{Etherscan}},
  title        = {Smart Contract Source Code for Address 0xa4cb0dce4849bdcad2d553e9e68644cf40e26cce},
  howpublished = {\url{https://etherscan.io/address/0xa4cb0dce4849bdcad2d553e9e68644cf40e26cce}},
  year         = {2026},
  note         = {Accessed: 2026-11-30}
}

@misc{etherscan_0x3aaee9963fc6b2fe485246bd6e3e77ef488a9f96,
  author       = {{Etherscan}},
  title        = {Smart Contract Source Code for Address 0x3aaee9963fc6b2fe485246bd6e3e77ef488a9f96},
  howpublished = {\url{https://etherscan.io/address/0x3aaee9963fc6b2fe485246bd6e3e77ef488a9f96\#code}},
  year         = {2026},
  note         = {Accessed: 2026-06-30}
}

@misc{etherscan_0xe331821bc94187c2649e932810a60204699d45cb,
  author       = {{Etherscan}},
  title        = {Smart Contract Source Code for Address 0xe331821bc94187c2649e932810a60204699d45cb},
  howpublished = {\url{https://etherscan.io/address/0xe331821bc94187c2649e932810a60204699d45cb\#code}},
  year         = {2026},
  note         = {Accessed: 2026-06-30}
}

@misc{etherscan_0x216e5861faea8e1e95e605a87537dc1237dde057,
  author       = {{Etherscan}},
  title        = {Smart Contract Source Code for Address 0x216e5861faea8e1e95e605a87537dc1237dde057},
  howpublished = {\url{https://etherscan.io/address/0x216e5861faea8e1e95e605a87537dc1237dde057\#code}},
  year         = {2026},
  note         = {Accessed: 2026-06-30}
}

@misc{etherscan_0x6300dbf3bf7de8c341ca09f5db86a65d69cb68d6,
  author       = {{Etherscan}},
  title        = {Smart Contract Source Code for Address 0x6300dbf3bf7de8c341ca09f5db86a65d69cb68d6},
  howpublished = {\url{https://etherscan.io/address/0x6300dbf3bf7de8c341ca09f5db86a65d69cb68d6\#code}},
  year         = {2026},
  note         = {Accessed: 2026-06-30}
}

@misc{etherscan_0xdf45d4ddc91fb8652e3964b0b594f51be94af351,
  author       = {{Etherscan}},
  title        = {Smart Contract Source Code for Address 0xdf45d4ddc91fb8652e3964b0b594f51be94af351},
  howpublished = {\url{https://etherscan.io/address/0xdf45d4ddc91fb8652e3964b0b594f51be94af351\#code}},
  year         = {2026},
  note         = {Accessed: 2026-06-30}
}

@misc{etherscan_0xdac17f958d2ee523a2206206994597c13d831ec7,
  author       = {{Etherscan}},
  title        = {Smart Contract Source Code for Tether USD (USDT) at Address 0xdac17f958d2ee523a2206206994597c13d831ec7},
  howpublished = {\url{https://etherscan.io/address/0xdac17f958d2ee523a2206206994597c13d831ec7\#code}},
  year         = {2026},
  note         = {Accessed: 2026-06-30}
}

@misc{etherscan_0x067eaee06cd02a904a4d87f1b5711383fb939264,
  author       = {{Etherscan}},
  title        = {Smart Contract Source Code for Address 0x067eaee06cd02a904a4d87f1b5711383fb939264},
  howpublished = {\url{https://etherscan.io/address/0x067eaee06cd02a904a4d87f1b5711383fb939264\#code}},
  year         = {2026},
  note         = {Accessed: 2026-06-30}
}

@misc{etherscan_0x9dfb34cfb4e44998817609ef69b38ab18dbb1690,
  author       = {{Etherscan}},
  title        = {Smart Contract Source Code for Address 0x9dfb34cfb4e44998817609ef69b38ab18dbb1690},
  howpublished = {\url{https://etherscan.io/address/0x9dfb34cfb4e44998817609ef69b38ab18dbb1690\#code}},
  year         = {2026},
  note         = {Accessed: 2026-06-30}
}

@misc{etherscan_0x2397321b301b80a1c0911d6f9ed4b6033d43cf51,
  author       = {{Etherscan}},
  title        = {Smart Contract Source Code for Address 0x2397321b301b80a1c0911d6f9ed4b6033d43cf51},
  howpublished = {\url{https://etherscan.io/address/0x2397321b301b80a1c0911d6f9ed4b6033d43cf51\#code}},
  year         = {2026},
  note         = {Accessed: 2026-06-30}
}

@article{ebrahimi2024large,
  title={A large-scale exploratory study on the proxy pattern in Ethereum},
  author={Ebrahimi, Amir M and Adams, Bram and Oliva, Gustavo A and Hassan, Ahmed E},
  journal={Empirical software engineering},
  volume={29},
  number={4},
  pages={81},
  year={2024},
  publisher={Springer}
}

@misc{etherscan_0x6cfe910c6c86fa1c47623652b40f2fd0afec24c1,
  author       = {{Etherscan}},
  title        = {Smart Contract Source Code for Address 0x6cfe910c6c86fa1c47623652b40f2fd0afec24c1},
  howpublished = {\url{https://etherscan.io/address/0x6cfe910c6c86fa1c47623652b40f2fd0afec24c1\#code}},
  year         = {2026},
  note         = {Accessed: 2026-06-30}
}

@misc{etherscan_0x265353152cdf1db4f00994a5e4113d7b4aaaa4a1,
  author       = {{Etherscan}},
  title        = {Smart Contract Source Code for Address 0x265353152cdf1db4f00994a5e4113d7b4aaaa4a1},
  howpublished = {\url{https://etherscan.io/address/0x265353152cdf1db4f00994a5e4113d7b4aaaa4a1\#code}},
  year         = {2026},
  note         = {Accessed: 2026-06-30}
}

@misc{etherscan_0xbb0ca34c412e1f0fb39dede889c0f4645c8ebd71,
  author       = {{Etherscan}},
  title        = {Smart Contract Source Code for Address 0xbb0ca34c412e1f0fb39dede889c0f4645c8ebd71},
  howpublished = {\url{https://etherscan.io/address/0xbb0ca34c412e1f0fb39dede889c0f4645c8ebd71\#code}},
  year         = {2026},
  note         = {Accessed: 2026-06-30}
}

@misc{etherscan_0x9b75e7dd9c4e382209f06437d9daa45c36acca15,
  author       = {{Etherscan}},
  title        = {Smart Contract Source Code for Address 0x9b75e7dd9c4e382209f06437d9daa45c36acca15},
  howpublished = {\url{https://etherscan.io/address/0x9b75e7dd9c4e382209f06437d9daa45c36acca15\#code}},
  year         = {2026},
  note         = {Accessed: 2026-06-30}
}

@misc{dataset,
  author = {Sannini et al.},
  title = {A Semantic Taxonomy of Code-Comment
Inconsistencies in Smart Contracts Dataset},
  year = {2026},
  publisher = {Figshare},
  doi = {https://doi.org/10.6084/m9.figshare.32838284},
  url = {https://figshare.com/s/0bdeef8505e8be1c0866}
}

\end{document}